\documentclass[twocolumn]{aastex701}

\usepackage{hyperref}
\usepackage{amsmath}
\usepackage{caption}
\usepackage{longtable}
\usepackage{ulem}

\begin{document}

\title{Hydrogen-rich Superluminous Supernovae from Accretion-induced Collapse of White Dwarfs Powered by a Magnetar--Star Binary Engine}

\correspondingauthor{Jin-Ping Zhu; Ilya Mandel}

\author[orcid=0000-0002-9195-4904]{Jin-Ping Zhu}
\affiliation{School of Physics and Astronomy, Monash University, Clayton Victoria 3800, Australia}
\affiliation{OzGrav: The ARC Centre of Excellence for Gravitational Wave Discovery, Australia}
\affiliation{The Hong Kong Institute for Astronomy and Astrophysics, The University of Hong Kong, Pokfulam Road, Hong Kong, People's Republic of China}
\affiliation{Department of Physics, The University of Hong Kong, Pokfulam Road, Hong Kong, People's Republic of China}
\email[show]{\url{jpzhu.astro@gmail.com}}

\author[orcid=0000-0002-6134-8946]{Ilya Mandel}
\affiliation{School of Physics and Astronomy, Monash University, Clayton Victoria 3800, Australia}
\affiliation{OzGrav: The ARC Centre of Excellence for Gravitational Wave Discovery, Australia}
\email[show]{\url{ilya.mandel@monash.edu}}

\begin{abstract}

It has been proposed that, in certain scenarios, white dwarfs that exceed the Chandrasekhar limit through mass accretion or merger may undergo accretion-induced collapse (AIC), potentially forming fast-spinning, highly-magnetized neutron stars, known as ``magnetars.'' In this {\em{Letter}}, we propose that the wind from a newborn magnetar formed via an AIC event in a {binary with a main-sequence companion} may completely evaporate its companion. Magnetar energy injection can subsequently accelerate and heat the evaporated stellar material, powering a hydrogen-rich superluminous supernova (SLSN II) characterized by broad, but not narrow, H$\alpha$ emission features. The peak luminosities of these broad-lined SLSNe II span from $\sim10^{43}\,{\rm{erg}}\,{\rm{s}}^{-1}$ for magnetars with initial spin periods of $P_{\rm{i}}\sim10\,{\rm{ms}}$ to $\sim10^{45}\,{\rm{erg}}\,{\rm{s}}^{-1}$ for those with $P_{\rm{i}}\sim1\,{\rm{ms}}$, with peak times typically ranging from several days to several tens of days. These anticipated lightcurve properties are broadly consistent with those of observed broad-lined SLSNe II potentially powered by magnetars. The AIC ejecta, with lower masses and higher velocities than the evaporated stellar material, can be heated by both radioactive decay and the magnetar, producing transients with optical peak luminosities of $\lesssim10^{43}\,{\rm{erg}}\,{\rm{s}}^{-1}$ and peak times $\sim1\,{\rm{day}}$. These AIC transients may appear as early-time bumps preceding the main SLSNe II emission but are challenging to detect with survey projects. This ``magnetar–star binary engine'' provides a possible AIC-based origin for broad-lined SLSNe II, whose progenitors and energy sources are still under active debate. {With an inferred rate density of $\sim100\,{\rm{Gpc}}^{-3}\,{\rm{yr}}^{-1}$, AIC events with main-sequence companions could explain broad-lined SLSNe II rate density if $\sim14-60\%$ produce magnetars.} 
 
\end{abstract}


\section{Introduction} \label{sec:Intro}

Superluminous supernovae (SLSNe), as the name suggests, are a class of SN explosions characterized by exceptionally high peak luminosities {(peak absolute magnitudes $\lesssim -21$)}, often exceeding those of normal events by a factor of $\gtrsim100$ \citep{Galyam2012,Galyam2019}.  Based on the presence of hydrogen in their spectra, SLSNe can be classified into hydrogen-poor \citep[SLSN I;][]{Qumiby2011} and hydrogen-rich \citep[SLSN II;][]{Galyam2012} events. Due to their long-lasting and luminous nature, SLSNe require energy sources beyond those powering normal SNe to drive their emissions, with alternative scenarios including (1) radioactive decay of a large amount of $^{56}$Ni produced in the electron-positron pair-instability SNe \citep{Galyam2012,Kasen2011,Nicholl2013}; (2) interaction between the ejecta and circumstellar material (CSM) with the ejecta kinetic energy being converted into radiation \citep{Smith2007,Chevalier2011,Chatzopoulos2012,Chatzopoulos2013,Moriya2013,Liu2018}; (3) energy ejection from a central engine, such as the spin-down of a newborn millisecond magnetar \citep{Kasen2010,Woosley2010} or accretion onto a black hole \citep{Dexter2013,Tsuna2025}. While the magnetar central engine has been widely employed in the literature to explain the observed SLSN I emissions \citep[e.g.,][]{Chatzopoulos2013,Inserra2013,Wang2015,Yu2017,Nicholl2017,Liu2017,Blandchard2020,Liu2022,Chen2023,Hu2023,Gomez2024,Zhang2025}, other scenarios, by contrast, appear limited to addressing only specific individual SLSN I events \citep[e.g.,][]{Moriya2018,Lin2023,Schulze2024}. 

Compared to SLSNe I, SLSNe II are rarer and have been less extensively studied. A group of SLSNe II show narrow H$\alpha$ lines in their spectra, and are therefore called SLSNe IIn \citep{Ofek2007,Smith2007,Pessi2025,Hu2026}, suggesting that CSM interaction is probably the main mechanism powering these events. The recombination of ionized CSM can produce these narrow lines. Distinct from the known class of SLSN IIn, other typical SLSNe II exhibit broad but no narrow H$\alpha$ emission lines \citep{Miller2009,Gezari2009,Inserra2018,Kangas2022,Pessi2023}, whose origin is still under debate. Lightcurve models of four broad-lined SLSNe II by \cite{Yu2017} and \cite{Inserra2018} disfavor the CSM interaction scenario, with better explanations provided by the magnetar central engine. However, a more detailed analysis of 14 broad-lined SLSNe II by \cite{Kangas2022} suggests that distinguishing between the CSM interaction and magnetar engine scenarios remains challenging based on lightcurve modeling alone. \citet{Kangas2022,Kangas2026} also pointed out that some very luminous broad-lined SLSNe II (and even some SLSNe IIn), with radiated energies exceeding a few $\times 10^{51}\,{\rm erg}$, which is the expected {outflow kinetic} energy from the neutrino-driven explosion mechanism, may not be explainable by the CSM interaction, tentatively suggesting the presence of another power source, such as a magnetar central engine. Therefore, the magnetar central engine has emerged as a promising alternative to explain a fraction of SLSNe II. {However, the formation of rapidly rotating magnetars in hydrogen-rich progenitors remains challenging, as the stellar cores may lose a substantial fraction of their angular momentum through core--envelope coupling before collapse \citep{Spruit2002,Fuller2019}. In this context, the role of rapidly rotating magnetars in powering broad-lined SLSNe II has yet to be firmly established.}

Accretion-induced collapse (AIC) refers to the process in which a white dwarf (WD), having accumulated sufficient mass through accretion or merger to approach or exceed the Chandrasekhar limit, eventually collapses into a neutron star (NS) rather than exploding as a Type Ia SN. There are two classic kinds of progenitor models of AIC events, including the single-degenerate model and the double-degenerate model. In the single-degenerate channel, AIC may occur either when an oxygen-neon-magnesium (ONeMg) WD accretes hydrogen/helium-rich material from a non-degenerate companion, such as a main-sequence (MS), red giant, or helium star, or when a carbon-oxygen (CO) WD accretes helium-rich material from a helium-star companion \citep[e.g.,][]{Nomoto1991,Ivanova2004,Tauris2013,Wang2017,Brooks2017,Wang2018,Ruiter2019}. The double-degenerate model involves mergers of double CO/ONeMg WDs \citep[e.g.,][]{Nomoto1985,Saio1985}. 

Numerical simulations reveal that AIC events can produce $M_{\rm ej}\sim10^{-3}-10^{-1}\,M_\odot$ of ejecta at velocities of $v_{\rm ej}\sim0.1\,c$ with $c$ being the speed of light, originating from both unbound material during the WD collapse and outflows from the accretion disk \citep[e.g.,][]{Dessart2006,Dessart2007,Metzger2009,Darbha2010,Abdikamalov2010,Longo2023,Kuroda2025}. The radioactive decay of $^{56}$Ni and $r$-process elements, synthesized in disk outflows at levels of $\sim10^{-3}-10^{-2}\ M_\odot$, can power SN-like transients. These radioactive-powered SN-like transients are generally short-lived and underluminous, with expected peak luminosities of $\lesssim10^{41}\,{\rm erg}\,{\rm s}^{-1}$ and peak times of $\lesssim1\,{\rm day}$ \citep[e.g.,][]{Metzger2009,Darbha2010,Longo2023,Cheong2025,Kuroda2025}, making them challenging to detect. 

Through long-history accretion of mass and angular momentum from their binary companions, pre-AIC WDs are expected to attain rapid rotation, which is inherited by the newborn NSs formed after the collapse. For example, a pre-AIC WD with an equatorial radius of $\sim1000-2000\,{\rm km}$ can attain a high angular frequency of even a few ${\rm rad}\,{\rm s}^{-1}$ \citep[e.g.,][]{Yoon2005,Kuroda2025}. If the angular momentum is conserved during the AIC collapse, this can lead to the formation of an NS with an initial angular frequency $\Omega_{\rm i}$ of several $1000\,{\rm rad}\,{\rm s}^{-1}$, corresponding to an initial spin period $P_{\rm i}$ of a few milliseconds. Furthermore, strongly magnetized WDs with surface magnetic fields up to a few $\sim10^9\,{\rm G}$ have been observationally confirmed both in the isolated and the binary WDs \citep{Wickramasinghe2000}. Pre-AIC WDs possess even stronger fields due to their smaller radius. Assuming flux conservation, the magnetic fields of the newborn NSs might achieve several {$\sim10^{13}-10^{14}\,{\rm G}$}. Such strong magnetic fields may be further amplified by mechanisms such as the magnetorotational instability \citep{Balbus1991} or the Tayler–Spruit dynamo \citep{Spruit2002}, which have been shown in numerical simulations \citep[e.g.,][]{Dessart2007,Longo2023,Longo2026,Kuroda2025,HuZhang2026} to enhance the poloidal component $B_{\rm p}$ to strengths up to several $10^{15}\,{\rm G}$. Therefore, a millisecond magnetar \citep{Usov1992} is considered a plausible outcome of AIC, whose spin-down processes can enhance the peak luminosities of the resulting radioactive-powered transients \citep{Yu2015,Zhu2021,Longo2023,Kuroda2025}, and produce peculiar X-ray/radio emissions \citep{Piro2013,Piro2014,Yu2019}.

{Despite many studies of magnetar formation through AIC and of transients produced by the collapse itself, the inevitable interaction between the MW and companion, during which the companion can be stripped, remains poorly explored.} Most recently, \cite{Zhu2024} proposed a ``magnetar--star binary engine'' model, in which a millisecond magnetar is born from the core collapse of a Wolf--Rayet star in a close binary system with an MS companion. The energetic magnetar wind (MW) can power an SLSN I explosion and partially evaporate the MS companion, with the resulting evaporated stellar material potentially affecting the observed properties (multiple post-peak bumps, polarization, and late-time H$\alpha$ emissions) of the SN emission. In this {\em Letter}, we propose that the magnetar--star binary engine can also operate following the AIC of a WD with an MS star companion.  The newborn magnetar can evaporate its MS star companion and inject its rotational energy into the evaporated material, leading to a broad-lined SLSN II event. {We focus on MS rather than giant companions because the evaporation timescale is long compared to the binary's orbit, producing axi-symmetric outflows.}  The AIC ejecta, with a velocity much higher than that of the evaporated material, can be heated by radioactive decay and the magnetar, powering a short-lived and faint SN-like transient in the optical that may appear as an early-time bump in the magnetar-powered SLSN emission. This {\em Letter} is organized as follows. {Section~\ref{sec:EngineModel} introduces the magnetar--star binary engine and presents order-of-magnitude estimates of key properties for AIC transients and broad-lined SLSNe II. In Section \ref{sec:Model}, we develop a detailed semi-analytical model for the coupled evolution of AIC ejecta and evaporated material, simulate the lightcurves, and explore the observational properties of both transients powered by the magnetar--star binary engine.} The conclusions and discussion are in Section \ref{sec:Conclusions}.

\section{Magnetar--Star Binary Engines and Analytic Estimates for Transients} \label{sec:EngineModel}

\begin{figure*}
\centering
\includegraphics[width=0.95\linewidth]{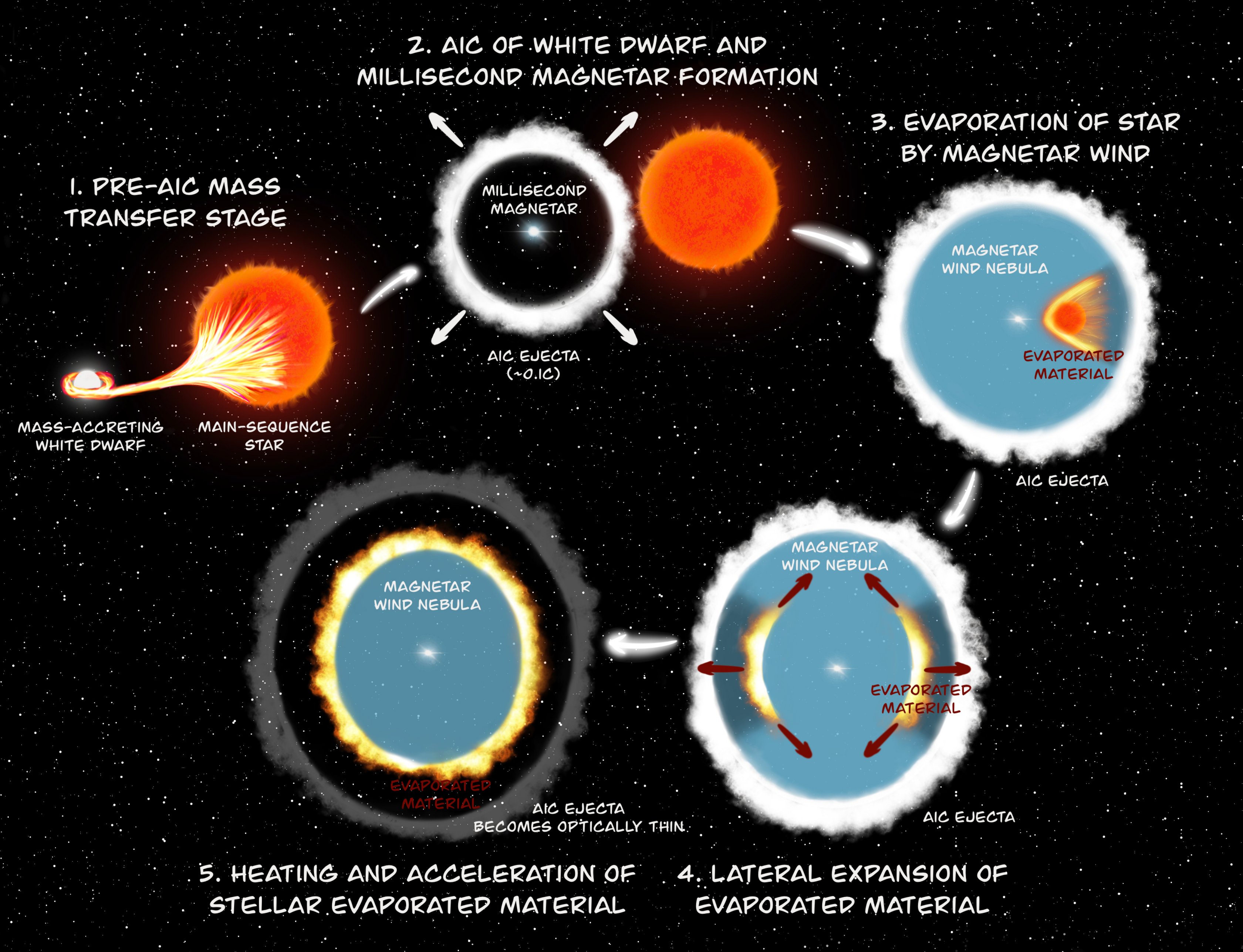}
\caption{Schematic illustration of the physical stages of a broad-lined SLSN II from AIC of a WD powered by a magnetar–star binary engine.}
\label{fig:Illustration}
\end{figure*} 

In Figure \ref{fig:Illustration}, we present a schematic illustration depicting the stages of the magnetar--star binary engine for an AIC event: (1) the pre-AIC mass transfer stage, (2) the AIC of the WD into a magnetar, (3) the evaporation of the MS star by the MW, (4) the AIC transient and the lateral expansion of the evaporated material, (5) the heating and acceleration of the evaporated material leading to a broad-lined SLSN II. {In this section, we carry out an order-of-magnitude analysis of these
processes and the properties of the resulting transients, with detailed modeling presented in Section~\ref{sec:Model}.}

\subsection{{Magnetar Spin-down and Companion Evaporation}}

The newborn rapidly rotating magnetar formed after an AIC event would lose its rotational energy via the spin-down processes. Assuming magnetic dipole radiation from a magnetar with an initial spin period $P_{\rm i}$ and a polar strength of $B_{\rm p}$, the spin-down luminosity is given by \citep{Ostriker1971}
\begin{equation}
\label{equ:SpinDown}
    L_{\rm sd}(t) = \frac{L_{\rm sd,i}}{(1+t/t_{\rm sd})^2},
\end{equation}
where $L_{\rm sd,i}\simeq E_{\rm rot}/t_{\rm sd}=B_{\rm p}^2R_{\rm mag}^6\Omega_{\rm i}^4/6c^3\simeq10^{47}B_{\rm p,14}^2P_{\rm i,-3}^{-4}\,{\rm erg}\,{\rm s}^{-1}$ is the initial luminosity, $t_{\rm sd}=3c^3I_{\rm mag}/B_{\rm p}^2R_{\rm mag}^6\Omega_{\rm i}^2\simeq2\times10^5\,B_{\rm p,14}^{-2}P_{\rm i,-3}^2\,{\rm s}$ is the spin-down timescale, $E_{\rm rot}=I_{\rm mag}\Omega_{\rm i}^2/2\simeq2\times10^{52}P_{\rm i,-3}^{-2}\,{\rm erg}$ is the rotational energy, $\Omega_{\rm i}=2\pi/P_{\rm i}$ is the initial angular velocity, and $I_{\rm mag}\simeq10^{45}\,{\rm g}\,{\rm cm}^2$ is the moment of inertia, respectively. Hereafter, we use the conventional notation $Q_x\equiv Q/10^x$ in cgs units.

When an AIC event occurs, the companion star {of mass $M_\star$} must have already expanded to fill its Roche lobe, and thus the ratio of its radius $R_\star$ to the orbital separation $a$ can be expressed as \citep{Eggleton1983}:
\begin{equation}
    \frac{R_\star}{a} \approx \frac{0.49q^{2/3}}{0.6q^{2/3}+\ln(1+q^{1/3})},
\end{equation}
where $q=M_\star/M_{\rm mag}$ with $M_{\rm mag}$ being the mass of the magnetar. Detailed stellar evolution simulations \citep[e.g.,][]{Tauris2013,Ruiter2019} reveal that, for AIC events in systems with MS star donors, the donor star mass $M_\star$ typically lies in the range of $\sim1-2\,M_\odot$, with orbital periods $P_{\rm orb}$ spanning $\sim0.3$ to $4\,{\rm days}$ (orbital separation $a$ spanning a few $R_\odot$ to $\sim10\,R_\odot$). This suggests the mass ratio typically falls in the range $q\sim1-2$, yielding a narrow range for $R_\star/a\sim0.38-0.44$. For simplicity, we assume $q\sim1$ and hence $R_\star/a\sim0.38$ in the subsequent calculations. Due to the small ejecta mass and the weak natal kick {expected for} AIC, we assume that the binary orbit remains circular and retains its original orbital period.

{Inside the AIC ejecta, the MW from the newborn magnetar, containing abundant $e^\pm$, can heat the companion's surface through high-energy particle and photon interactions, thereby driving the evaporation of the companion at a rate of}
\begin{equation}
\begin{split}
    &\dot{M}_{\rm ev}\approx f\left(\frac{R_\star}{a}\right)^2\frac{L_{\rm sd,i}}{2v_{\rm esc}^2} \\
    &\approx0.4\,f_{-1}\left(\frac{M_\star}{2M_\odot}\right)^{-1}\left(\frac{R_\star}{3R_\odot}\right)L_{\rm sd,i,45.5}\,M_\odot\,{\rm day}^{-1},
\end{split}
\end{equation}
where $f$ is the fraction of the incident wind energy that can be transferred to the companion star, which can easily be $0.1$ and may even approach unity\footnote{Unlike MW-driven evaporation, mass loss caused by {impulsive} SN ejecta-companion interaction \citep[e.g.,][]{HiraiYamada2015,Liu2015,Hirai2018} is generally {in}efficient at removing companion's material for MS companions, {while the more efficient mass stripping for giant companions scales with momentum rather than energy \citep{Hirai2014,Hirai2020}}.}. The escape velocity is given by $v_{\rm esc}=\sqrt{2GM_\star/R_\star}=504\,(M_\star/2\,M_\odot)^{1/2}(R_\star/3\,R_\odot)^{-1/2}\,{\rm km}\,{\rm s}^{-1}$, where $G$ is the gravitational constant. The total mass evaporated by the magnetar is
\begin{equation}
\begin{split}
    &M_{\rm ev}\sim \min(M_\star,\dot{M}_{\rm ev}t_{\rm sd}) \\
    &\approx\min\left[M_\star , 4.7\,f_{\rm -1}\,\left(\frac{M_\star}{2\,M_\odot}\right)^{-1}\left(\frac{R_\star}{3\,R_\odot}\right)P_{\rm i,-2.6}^{-2}\,M_\odot\right],
\end{split}
\end{equation}
determined solely by $f$, $P_{\rm i}$, $M_\star$, and $R_\star$. The timescale on which the companion can be completely evaporated by the MW can be estimated as
\begin{equation}
\label{equ:EvaporationTimescale}
    t_{\rm ev}\approx\frac{M_\star}{\dot{M}_{\rm ev}}=5.1\,f_{\rm -1}^{-1}\left(\frac{M_\star}{2M_\odot}\right)^2\left(\frac{R_\star}{3R_\odot}\right)^{-1}L_{\rm sd,i,45.5}\,{\rm day}.
\end{equation}
Previous statistical studies \citep[e.g.,][]{Liu2017,Nicholl2017,Yu2017,Hosseinzadeh2022,Chen2023,Konyves2025} revealed that the typical values of $L_{\rm sd,i}$ and $t_{\rm sd}$ for observed SLSNe I are $\sim3\times10^{45}\,{\rm erg}\,{\rm s}^{-1}$ and $\sim10\,{\rm days}$, respectively, corresponding to a magnetar with $P_{\rm i}\sim2.5\,{\rm ms}$ and $B_{\rm p}\sim10^{14}\,{\rm G}$. If the population properties of AIC magnetars are similar to those of SLSN I magnetars and the evaporation efficiency is sufficiently high ($f\gtrsim0.02$), many companion stars can be completely evaporated following AIC events.

The evaporated stellar material is expected to have a spiral morphology due to $t_{\rm ev}\gtrsim P_{\rm orb}$. It can expand outward along the equatorial orbital plane of the post-AIC magnetar-star binary, with an initial half-opening angle in the latitudinal direction of $\theta_{\rm ev,i}\sim\arcsin(R_\star/a)\sim R_\star/a$, and continuously interact with the MW.  However, it is difficult to describe the dynamics of the evaporated material semi-analytically because, for example, the material in different directions is evaporated at different times, and the late-time evaporated material could partially block the MW, thereby affecting the dynamics of the earlier evaporated material. To simplify the modeling, we do not consider the time-dependent evaporation process and instead assume that the evaporated material is instantaneously formed after the AIC event, {since the evaporation timescale is shorter than the \cite{Arnett1982} lightcurve timescale}. Hereafter, the evaporated material is considered to form a torus-like structure around the equatorial plane and expand with an isotropic velocity within the torus. 

\subsection{{Order-of-magnitude Estimates for} AIC Transients and Broad-lined SLSNe II}\label{sec:EmissionProperties}

The radioactive decay of $^{56}$Ni and $r$-process elements can heat the AIC ejecta, producing a radioactive-powered SN-like transient. Its peak time can be determined by the effective diffusion time of
\begin{equation}
\begin{split}
    t_{\rm ej,d}&\sim\left(\frac{\kappa_{\rm ej}M_{\rm ej}}{4\pi v_{\rm ej,f}c}\right)^{1/2} \\
    &\approx0.7\left(\frac{M_{\rm ej}}{10^{-2}M_\odot}\right)^{1/2}\left(\frac{v_{\rm ej,f}}{0.1c}\right)^{-1/2}\,{\rm days},
\end{split}
\end{equation}
where $\kappa_{\rm ej}\approx0.2\,{\rm cm}^2{\rm g}^{-1}$ is the gray opacity reasonable for the AIC ejecta \citep[e.g.,][]{Longo2023,Kuroda2025} and {$v_{\rm ej,f}$ is the final AIC ejecta velocity, which may be significantly accelerated by the magnetar when $t_{\rm sd}\ll t_{\rm ej,d}$, given that magnetar's rotational energy greatly exceeds AIC ejecta kinetic energy.} Following the \cite{Arnett1982} law, the peak luminosity is approximately equal to the instantaneous radioactive luminosity at peak time. Thus, the peak luminosity from the decay of $^{56}$Ni can be estimated as
\begin{equation}
    L_{\rm ej,p}^{\rm Ni} \approx L_{\rm Ni}(t_{\rm eff,d})\approx7.9\times10^{40}\left(\frac{M_{\rm Ni}}{10^{-3}M_\odot}\right)\,{\rm erg}\,{\rm s}^{-1},
\end{equation}
with the second approximation valid for $t_{\rm ej,d}\ll\tau_{\rm Ni}$, where $L_{\rm Ni}(t)=(3.24e^{-t/\tau_{\rm Ni}}+0.73e^{-t/\tau_{\rm Co}})\times10^{10}(M_{\rm Ni}{/{\rm g})}\,{\rm erg}\,{\rm s}^{-1}$ is the radioactive decay heating rate of $^{56}$Ni and subsequent $^{56}$Co \citep{Nadyozhin1994}, $M_{\rm Ni}$ is the $^{56}$Ni mass, and $\tau_{\rm Ni}=8.8\,{\rm days}$ and $\tau_{\rm Co}=111.3\,{\rm days}$ are the decay timescales of $^{56}$Ni and $^{56}$Co, respectively. The radioactive decay of $r$-process elements can result in a peak luminosity of
\begin{equation}
\begin{split}
        L_{\rm ej,p}^{r} \approx& L_{r}(t_{\rm ej,d})\approx3.2\times10^{40}\left(\frac{M_{r}}{10^{-3}M_\odot}\right) \\ &\left(\frac{M_{\rm ej}}{10^{-2}M_\odot}\right)^{-0.65}\left(\frac{v_{\rm ej,f}}{0.1c}\right)^{0.65}\,{\rm erg}\,{\rm s}^{-1},
\end{split}
\end{equation}
where $L_{r}\approx10^{10} (M_{r}{/{\rm g})}(t/1\,{\rm day})^{-1.3}\,{\rm erg}\,{\rm s}^{-1}$ \citep{Korobkin2012} is the radioactive decay heating rate of $r$-process elements, {with $M_r$ being the mass of $r$-process elements}. The peak luminosity powered by radioactive decay is expected to be on the order of $10^{41}\,{\rm erg}\,{\rm s}^{-1}$, with a peak time typically $<1\,{\rm day}$, consistent with the simulation results of \cite{Metzger2009} and \cite{Darbha2010}.

The shocked evaporated material may undergo lateral expansion and eventually evolve into a quasi-spherical phase. We define the timescale required to reach the quasi-spherical phase as $t_{\rm sph}$, which is typically $\sim0.1-0.5\,{\rm days}$ based on our subsequent semi-analytical simulations in Section \ref{sec:DynamcisLightcurves} and is always shorter than the diffusion timescale $t_{\rm ej,d}$. Before the evaporated material reaches the quasi-spherical phase, only the MW energy that is not blocked by the evaporated material can be {deposited} into the AIC ejecta. This energy can be estimated as $\sim(1-\xi_{\rm ev})L_{\rm sd,i}\min(t_{\rm sd},t_{\rm sph})/2$, where the factor of $1/2$ approximately accounts for the lateral expansion of the evaporated material, reducing the energy received by the AIC ejecta from the MW, and $\xi_{\rm ev}=\sin\theta_{\rm ev}$ represents the fraction of the solid angle covered by the torus as seen from the magnetar, with $\theta_{\rm ev}$ denoting the half-opening angle in the latitudinal direction. After the quasi-spherical phase, since the photons have not yet diffused out, the majority of the injected energy is used for adiabatic expansion, with the internal energy evolving with radius as $\propto r^{-1}$ \citep{Nakar2010}. Thus, the internal energy at time $t$, {where $t_{\rm ej,d}\geq t \geq \min(t_{\rm sd},t_{\rm sph})$}, can be expressed as $E_{\rm ej}\sim(1-\xi_{\rm ev})L_{\rm sd,i}[\min(t_{\rm sd},t_{\rm sph})]^2/2t$.   This energy would eventually diffuse out as cooling emission, with a peak luminosity of $L_{\rm ej,p}^{\rm mag}\sim E_{\rm ej}(t_{\rm ej,d})/t_{\rm ej,d}$, which can be further expressed as
\begin{equation}
\begin{split}
\label{equ:PeakLuminosityMagnetar_AIC}
    &L_{\rm ej,p}^{\rm mag}\approx\frac{(1-\xi_{\rm ev})L_{\rm sd,i}[\min(t_{\rm sd},t_{\rm sph})]^2}{2t_{\rm ej,d}^2} \\
    &\approx 8\times10^{43}\,L_{\rm sd,i,45,5}\left(\frac{1-\xi_{\rm ev}}{0.62}\right)\left[\frac{\min(t_{\rm sd},t_{\rm sph})}{0.2\,{\rm days}}\right]^2\\
    &\left(\frac{M_{\rm ej}}{10^{-2}\,M_\odot}\right)^{-1}\left(\frac{v_{\rm ej,f}}{0.1\,c}\right)\,{\rm erg}\,{\rm s}^{-1}.
\end{split}
\end{equation}
Thus, the magnetar energy injection can produce a luminous peak that is significantly higher than that powered by radioactive decay. A newborn magnetar with a lower $P_{\rm i}$ and a higher $B_{\rm p}$, resulting in a higher $L_{\rm sd,i}$, is more likely to generate brighter AIC transients. However, the peaks of these magnetar-powered AIC transients can be extremely blue with temperatures of 
\begin{equation}
\begin{split}
    &T_{\rm ej,p}\approx\left(\frac{L_{\rm ej,p}}{4\pi\sigma_{\rm SB}v_{\rm ej,f}^2t_{\rm ej,d}^2}\right)^{1/4} \\
    &\approx 4.6\times10^4\,L_{\rm ej,p,44}^{1/4}\left(\frac{M_{\rm ej}}{10^{-2}\,M_\odot}\right)^{-1/4}\left(\frac{v_{\rm ej,f}}{0.1\,{c}}\right)^{-1/4}\,{\rm K},
\end{split}
\end{equation}
where $\sigma_{\rm SB}$ is the Stefan-Boltzmann constant. We thus expect that the primary emission of the magnetar-powered AIC transients lies in the extreme-ultraviolet and near-ultraviolet bands, while the optical band peak appears later with significantly lower luminosity.

{We next consider the emission from the evaporated material, whose kinetic and radiative energies are entirely derived from the magnetar energy injection.} Thus, the final velocity of the evaporated material can be estimated as $v_{\rm ev,f}\approx\sqrt{2{\eta_{\rm kin}}E_{\rm rot}/M_{\rm ev}}\approx0.03\,(M_{\rm ev}/2M_\odot)^{-1/2}{\eta_{\rm kin,0}^{1/2}}P_{\rm i,-2.6}^{-1}\,c\ll{0.1\,c}\lesssim v_{\rm ej,f}$, implying that the evaporated material is generally unable to catch up to the AIC ejecta, {despite $E_{\rm rot}$ being much larger than the kinetic energy of AIC ejecta}.  Here $\eta_{\rm kin}$ is the efficiency of converting the initial magnetar rotational energy of into the kinetic energy of the evaporated material, which decreases with increasing $t_{\rm sd}$, and thus tends to be higher and closer to unity for stronger $B_{\rm p}$ and shorter $P_{\rm i}$. {This is because, as $t_{\rm sd}$ approaches or exceeds $t_{\rm ev,d}$, a larger fraction of the injected energy can escapees as radiation rather than accelerating the evaporated material via adiabatic expansion. } The diffusion timescale of the evaporated material can be expressed as
\begin{equation}
\begin{split}
\label{equ:DiffusionTimescale_EV}
    t_{\rm ev,d}&\sim\left(\frac{\kappa_{\rm ev}M_{\rm ev}}{4\pi v_{\rm ev,f}c}\right)^{1/2} \\
    &\approx23\,\left(\frac{M_{\rm ev}}{2\,M_\odot}\right)^{3/4}\eta_{\rm kin,0}^{-1/4}P_{\rm i,-2.6}^{1/2}\,{\rm days},
\end{split}
\end{equation}
where $M_{\rm ev}$ is the mass of the evaporated material and  $\kappa_{\rm ev}\approx0.34\,{\rm cm^2{\rm g}^{-1}}$ is the gray opacity of the fully ionized hydrogen-rich material \citep{Moriya2011,Chatzopoulos2012}. Then, the peak luminosity can be estimated as
\begin{equation}
\label{equ:PeakLuminosity_EV}
\begin{aligned}
&L_{\rm ev,p}\approx L_{\rm sd}(t_{\rm ev,d})\\
&\approx
\begin{cases}
\begin{aligned}
&9\times10^{43}
\left(\frac{M_{\rm ev}}{2\,M_\odot}\right)^{-3/2}
\eta_{\rm kin,0}^{1/2}\\
&\quad\times B_{\rm p,14.5}^{-2}
P_{\rm i,-2.6}^{-1}
\,{\rm erg\,s^{-1}},
\end{aligned}
& {\rm if}~t_{\rm ev,d}\gg t_{\rm sd},\\[8pt]
\begin{aligned}
&2\times10^{44}
B_{\rm p,13.5}^{2}
P_{\rm i,-2.6}^{-4}\\
&\quad\times {\rm erg\,s^{-1}},
\end{aligned}
& {\rm if}~t_{\rm ev,d}\ll t_{\rm sd},
\end{cases}
\end{aligned}
\end{equation}
{where the peak luminosity is determined by the declining spin-down tail for $t_{\rm ev,d}\gg t_{\rm sd}$ and the spin-down plateau for $t_{\rm ev,d}\ll t_{\rm sd}$, respectively.} The peak emission of these magnetar-powered transients primarily lies in the optical to ultraviolet bands, corresponding to temperatures of
\begin{equation}
\begin{aligned}
&T_{\rm ev,p}
\approx\left(
\frac{L_{\rm ev,p}}
{4\pi\sigma_{\rm SB}v_{\rm ev,f}^2t_{\rm ev,d}^2}
\right)^{1/4}\\
&\approx
\begin{cases}
\begin{aligned}
&1.4\times10^4
\left(\frac{M_{\rm ev}}{2M_\odot}\right)^{-1/2}\\
&\quad\times B_{\rm p,14.5}^{-1/2}\,{\rm K},
\end{aligned}
& t_{\rm ev,d}\gg t_{\rm sd},\\[8pt]
\begin{aligned}
&1.7\times10^4
\left(\frac{M_{\rm ev}}{2M_\odot}\right)^{-1/8}\\
&\quad\times\eta_{\rm kin,0}^{-1/8}
B_{\rm p,13.5}^{1/2}
P_{\rm i,-2.6}^{-3/4}\,{\rm K},
\end{aligned}
& t_{\rm ev,d}\ll t_{\rm sd}.
\end{cases}
\end{aligned}
\end{equation}
As the evaporated material is dominated by hydrogen, the observed transients are expected to appear as SLSNe II, characterized by broad rather than narrow H$\alpha$ emission features.

\section{Dynamics and Lightcurve} \label{sec:Model}
\subsection{Modeling}

After evaporation, the powerful MW {inflates a high-pressure bubble that} can sweep the evaporated material into a shocked shell and push it outward, during which the dynamical evolution can be determined by
\begin{equation}
\label{equ:VelocityEvolution_EV}
    \frac{dv_{\rm ev}}{dt} = \frac{4\pi r_{\rm ev}^2\xi_{\rm ev}p_{\rm ev}}{M_{\rm ev}}
\end{equation}
and
\begin{equation}
\label{equ:RadiusEvolution_EV}
    \frac{dr_{\rm ev}}{dt} = v_{\rm ev},
\end{equation}
where $M_{\rm ev}\simeq M_\star$, $v_{\rm ev}$, $r_{\rm ev}$, are the mass, velocity, and radius of the evaporated material, respectively, and $p_{\rm ev}$ is the pressure that can be related to the internal energy $E_{\rm ev}$ as $p_{\rm ev}=E_{\rm ev}/(4\pi r_{\rm ev}^3\xi_{\rm ev})$. Since the effect of radiative losses on the internal energy evolution is minor at early times, the evolution of the internal energy can be expressed as
\begin{equation}
\label{equ:EnergyEvolution_EV}
    \frac{dE_{\rm ev}}{dt} \approx \xi_{\rm ev}L_{\rm sd} - L_{\rm ev}-p_{\rm ev}\frac{dV_{\rm ev}}{dt},
\end{equation}
where $p_{\rm ev}dV_{\rm ev}/dt=4\pi r_{\rm ev}^2\xi_{\rm ev}p_{\rm ev}v_{\rm ev}$ is the adiabatic cooling rate, {with the lost internal energy doing work to accelerate the evaporated material}, $V_{\rm ev}=4\pi r_{\rm ev}^3\xi_{\rm ev}/3$ is the enclosed volume, and $L_{\rm ev}$ is the bolometric luminosity of the evaporated material. {We include only the magnetar spin-down power $L_{\rm sd}$ (i.e., Equation \ref{equ:SpinDown}), as radioactive heating is expected to be always secondary (see Section \ref{sec:EmissionProperties}).}

The shocked, torus-like evaporated material may undergo lateral expansion similar to that considered in gamma-ray burst jets \citep[e.g.,][]{Rhoads1999,Sari1999,Huang2000,Granot2012,Zhang2018}. The lateral expansion of the evaporated material is determined by the sound speed $c_{\rm s}\approx\sqrt{5}v_{\rm ev}/3$ \citep{Huang2000}, appropriate for non-relativistic shocked evaporated material, with the evolution of the opening angle $\theta_{\rm ev}$ described as
\begin{equation}
\label{equ:OpenningAngleEvolution_EV}
    \frac{d\theta_{\rm ev}}{dt}= \begin{cases}
c_{\rm s}/r_{\rm ev},& \text{if}\;\theta_{\rm ev}<\pi/2, \\
0,& \text{if}\;\theta_{\rm ev}=\pi/2.
\end{cases}
\end{equation}
Furthermore, the evaporated material can expand due to thermal motion, with a velocity of $v_{\rm th}=\sqrt{2k_{\rm B}T/m_p}\sim4.1\times10^6\,T_5^{1/2}\,{\rm cm}\,{\rm s}^{-1}\ll c_{\rm s}$, which is much lower than the sound speed and is therefore ignored in our modeling, where $k_{\rm B}$ is the Boltzmann constant, $T$ is the temperature, and $m_p$ is the proton mass.

The MW that is not blocked by the evaporated material can heat and accelerate the AIC ejecta, leading to higher velocities and brighter emissions along the polar directions. For simplicity, we assume that the unblocked MW energy is uniformly deposited into the AIC ejecta and that the resulting emission is approximately isotropic, yielding the internal energy ($E_{\rm ej}$) evolution as:
\begin{equation}
\label{equ:EnergyEvolution_AIC}
    \frac{dE_{\rm ej}}{dt} \approx L_{\rm Ni} + L_{r} +(1-\xi_{\rm ev})L_{\rm sd} - L_{\rm ej} - p_{\rm ej}\frac{dV_{\rm ej}}{dt},
\end{equation}
where  $L_{\rm ej}$ is the bolometric luminosity of the AIC ejecta. The term $p_{\rm ej}dV_{\rm ej}/dt=4\pi r_{\rm ej}^2p_{\rm ej}v_{\rm ej}$ represents the adiabatic cooling rate, {with the lost internal energy doing work to accelerate the AIC ejecta}, where $p_{\rm ej}\approx E_{\rm ej}/(4\pi r_{\rm ej}^3)$, {$V_{\rm ej}=4\pi r_{\rm ej}^3/3$}, $r_{\rm ej}$, and $v_{\rm ej}$ are the pressure, {enclosed volume,} radius, and velocity of the AIC ejecta, respectively. Similar to Equations (\ref{equ:VelocityEvolution_EV}) and (\ref{equ:RadiusEvolution_EV}), the dynamical evolution of the AIC ejecta can be expressed by
\begin{equation}
\label{equ:VelocityEvolution_AIC}
    \frac{dv_{\rm ej}}{dt} = \frac{4\pi r_{\rm ej}^2p_{\rm ej}}{M_{\rm ej}},
\end{equation}
and
\begin{equation}
\label{equ:RadiusEvolution_AIC}
    \frac{dr_{\rm ej}}{dt}=v_{\rm ej}.
\end{equation}

Following \cite{Kasen2010}, the bolometric luminosity from the AIC ejecta can be roughly determined by
\begin{equation}
    L_{\rm ej}=\frac{cE_{\rm ej}}{r_{\rm ej}\tau_{\rm ej}}(1-e^{-\tau_{\rm ej}}),
\end{equation}
where $\tau_{\rm ej}\approx\kappa_{\rm ej}M_{\rm ej}/(4\pi r_{\rm ej}^2)$ is the optical depth of the AIC ejecta. In the optically thick limit ($\tau_{\rm ej}\gg1$) the luminosity is {$L_{\rm ej} \approx cE_{\rm ej}/(r_{\rm ej}\tau_{\rm ej})$} and in the optically thin limit ($\tau_{\rm ej}\ll1$) it is $L_{\rm ej} \approx cE_{\rm ej}/r_{\rm ej}$  . The bolometric luminosity from the evaporated material is thus
\begin{equation}
    L_{\rm ev}=\frac{cE_{\rm ev}}{r_{\rm ev}(\tau_{\rm ej}+\tau_{\rm ev})}(1-e^{-\tau_{\rm ej}-\tau_{\rm ev}}),
\end{equation}
where $\tau_{\rm ev}\approx\kappa_{\rm ev}M_{\rm ev}/(4\pi r_{\rm ev}^2\xi_{\rm ev})$ is the optical depth of the evaporated material.

Given the initial conditions, the dynamics and lightcurves of the AIC ejecta and evaporated material can be simulated by solving Equations (\ref{equ:VelocityEvolution_EV})$-$(\ref{equ:RadiusEvolution_AIC}).

\subsection{Results} \label{sec:DynamcisLightcurves}

\begin{figure}
\centering
\includegraphics[width=0.9\linewidth, trim = 70 0 80 0, clip]{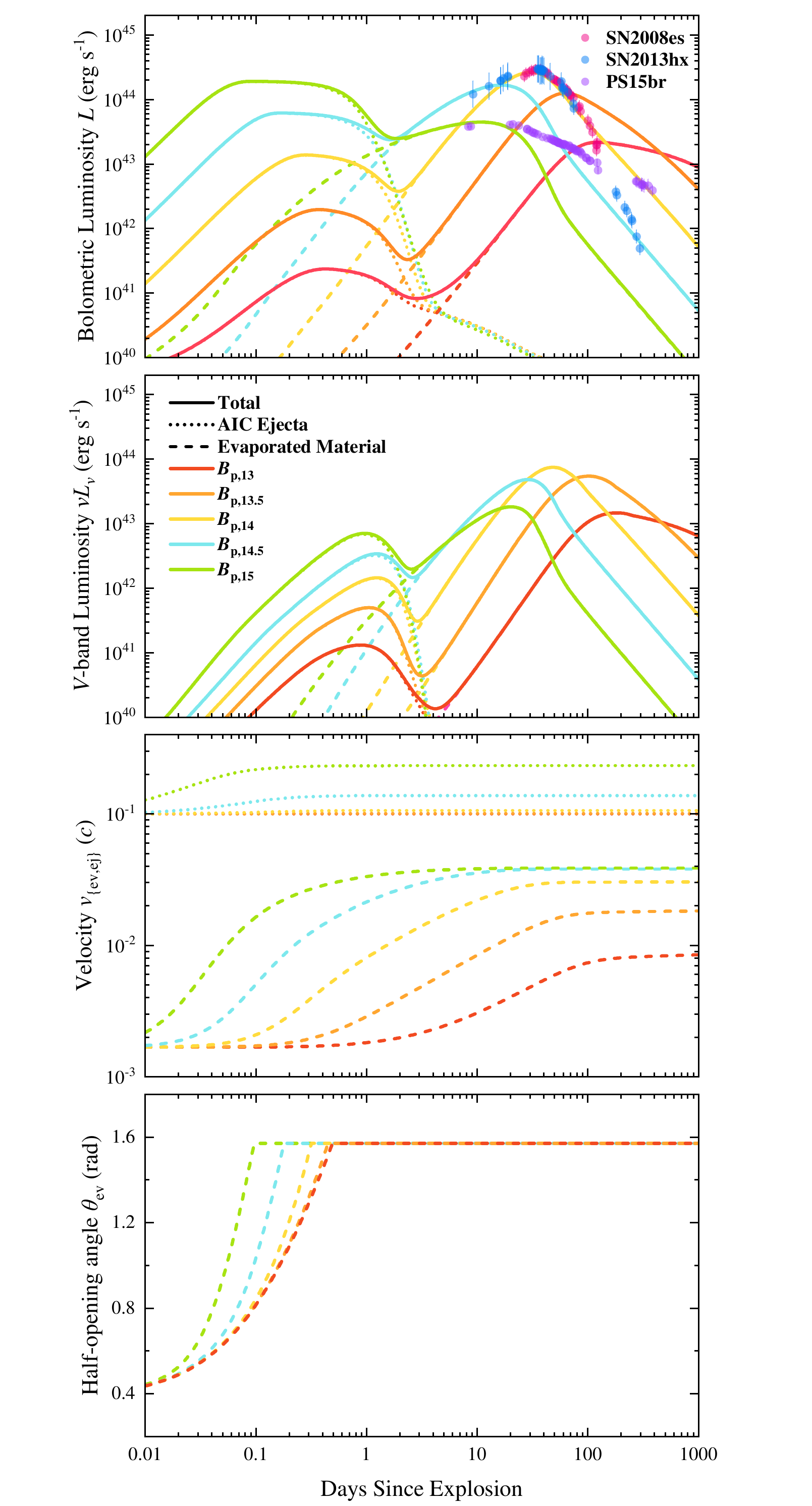}
\caption{Evolution of bolometric (top) and $V$-band lightcurves (upper-middle), velocities of the AIC ejecta and evaporated material (lower-middle), and half-opening angles of the evaporated material (bottom) in AIC events with $M_{\rm ev}=M_\star=2\,M_\odot$, $R_\star=3\,R_\odot$, $M_{\rm ej}=10^{-2}\,M_\odot$, $M_{\rm Ni}=10^{-3}\,M_\odot$, $M_r=10^{-3}\,M_\odot$, $P_{\rm i}=2.5\,{\rm ms}$, and $B_{\rm p}$ in the range of $10^{13}-10^{15}\,{\rm G}$. The dotted, dashed, and solid lines represent the characteristics of the AIC ejecta, the evaporated material, and their combined contribution, respectively. The purple, blue, and violet points show the data for three representative broad-lined SLSNe II, SN\,2008es, SN\,2013hx, and PS15br, which are potentially powered by a magnetar, collected from \citet{Inserra2018}. {The late-time deviation between lightcurve and observed data for SN\,2013hx} {is a consequence of neglecting} energy leakage {in our model} \citep{Wang2015}.}
\label{fig:Dynamcis}
\end{figure} 

Figure \ref{fig:Dynamcis} shows the dynamics and simulated lightcurves of the AIC ejecta and evaporated material for $M_{\rm ev}=M_\star=2\,M_\odot$, $R_\star=3\,R_\odot$, $M_{\rm ej}=10^{-2}\,M_\odot$, $M_{\rm Ni}=10^{-3}M_\odot$, $M_{r}=10^{-3}\,M_\odot$, $P_{\rm i}=2.5\,{\rm ms}$, and various $B_{\rm p}$ by setting the initial conditions of $v_{\rm ev,i}=v_{\rm esc}$, $r_{\rm ev,i}=a=8\,R_\odot$, $E_{\rm ev,i}=0$, $\theta_{\rm ev,i}=R_\star/a\sim0.38$, $v_{\rm ej,i}=0.1\,c$, $r_{\rm ej,i} = a$ {so we start tracking the ejecta outside the companion location}, and $E_{\rm ej,i}=0$.

Figure \ref{fig:Dynamcis} shows that stronger magnetic fields lead to more rapid and efficient acceleration of both the AIC ejecta and evaporated material by the magnetar central engine. This is because stronger magnetic fields correspond to shorter spin-down timescales, which enhance the rate of energy injection and the efficiency of adiabatic loss. Furthermore, we find that the higher rate of energy injection of the evaporated material results in a faster transition to the quasi-spherical phase, with the transition occurring between $\sim0.1-0.5\,{\rm days}$.

Due to the constraint on $t_{\rm sph}$ following Equation (\ref{equ:PeakLuminosityMagnetar_AIC}), a weaker magnetic field leads to a smaller spin-down luminosity, significantly reducing the amount of magnetar injected energy absorbed by the AIC ejecta and producing a fainter emission. This leads to a wide distribution of the peak bolometric luminosity of AIC transients, as shown in {the top panel of Figure  \ref{fig:Dynamcis}}, ranging from $\sim10^{41}\,{\rm erg\,s}^{-1}$ for faint, radioactive-powered events that are weakly affected by magnetars with low magnetic fields, to as high as $\sim10^{45}\,{\rm erg\,s}^{-1}$ for events dominated by strong magnetar spin-down with high magnetic fields. With stronger magnetic fields, the magnetar injects more energy into the AIC ejecta, resulting in higher ejecta velocities and hence shorter peak times. As a result, the peak time decreases from $\sim0.6\,{\rm days}$ to as short as $\sim0.1\,{\rm days}$, implying that AIC transients are expected to be short-lived. Furthermore, as discussed in Section \ref{sec:EmissionProperties}, AIC transients can have very high temperatures at peak, with emissions primarily in the extreme-ultraviolet and soft X-ray bands, currently difficult to detect and identify via existing surveys. Figure \ref{fig:Dynamcis} additionally shows the simulated $V$-band lightcurves of AIC transients, which peak at $\sim1\,{\rm day}$ and last for $\sim2-3\,{\rm days}$. The $V$-band peak luminosities, distributed over $\sim10^{41}-10^{43}\,{\rm erg}\,{\rm s}^{-1}$, are much lower than their bolometric peaks, especially for magnetars with high magnetic fields.

{We now turn to the later magnetar-powered emission from the evaporated material, which produces the main broad-lined SLSN II peak.} For a fixed $P_{\rm i} \sim 2.5\,{\rm ms}$, Figure \ref{fig:Dynamcis} reveals that both the bolometric and optical lightcurves show close similarity around and after the peaks. The peak time of the broad-lined SLSNe II consistently decreases with increasing magnetic field strength, because a shorter spin-down timescale implies more rapid early adiabatic expansion, and hence a shorter diffusion timescale {(see Equation \ref{equ:DiffusionTimescale_EV})}. Furthermore, as the magnetar magnetic field increases, the peak luminosity of broad-lined SLSNe II first rises and then declines, lying in the range of $\sim2\times10^{43}-2\times10^{44}\,{\rm erg}\,{\rm s}^{-1}$. {This behavior can be easily understood from Equation (\ref{equ:PeakLuminosity_EV})}. When the magnetic field is strong (e.g., $B_{\rm p}\gtrsim10^{14}\,{\rm G}$), where $t_{\rm sd} \ll t_{\rm ev,d}$, the peak luminosity can be $L_{\rm ev,p} \sim L_{\rm sd,i} t_{\rm sd}^2 / t_{\rm ev,d}^2 \propto B_{\rm p}^{-2} $, indicating that an increasing magnetic field leads to a lower peak luminosity. In contrast, when the magnetic field is weak (e.g., $B_{\rm p}\lesssim10^{14}\,{\rm G}$) and $t_{\rm sd} \gg t_{\rm ev,d}$, we have $L_{\rm ev,p} \sim L_{\rm sd,i} \propto B_{\rm p}^2 $, meaning that a higher magnetic field results in a higher peak luminosity. 

\begin{figure}
\centering
\includegraphics[width=1\linewidth, trim = 70 55 105 60, clip]{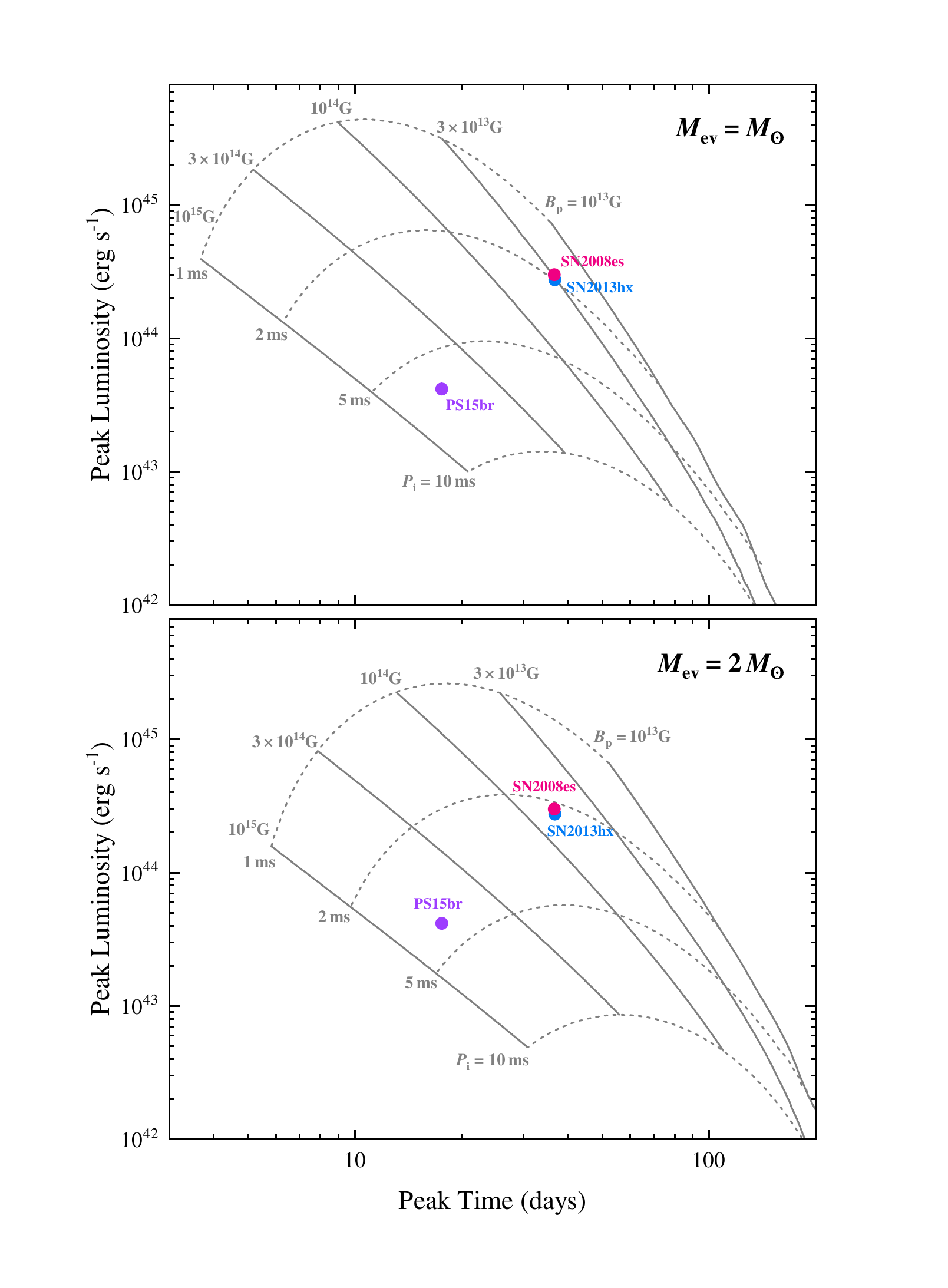}
\caption{Dependence of the peak luminosity and peak time of the magnetar-powered SLSN II emission {from evaporated ejecta} on the initial spin period, magnetic field, and the mass of the evaporated material. The solid lines correspond to fixed magnetic fields of $B_{\rm p}=10^{13}\,{\rm G},$\, $3\times10^{13}\,{\rm G},$\, $10^{14}\,{\rm G},$\, $3\times10^{14}\,{\rm G},$ and $10^{15}\,{\rm G}$ with varying initial spin periods, while the dashed lines are for fixed initial spin periods of $P_{\rm i}=1\,{\rm ms},$\,$2\,{\rm ms}$,\,$5\,{\rm ms},$ and $10\,{\rm ms}$ with varying magnetic field strengths. Two different masses of the evaporated material, i.e., $M_{\rm ev}=1\,M_\odot$ (top panel) and $2\,M_\odot$ (bottom panel), are considered. The magnetar parameter data for three representative broad-lined SLSNe II, SN\,2008es, PS15br, and SN\,2013hx are collected from \citet{Inserra2018}. }
\label{fig:Peak}
\end{figure} 

Besides the impact of the magnetic field, in Figure \ref{fig:Peak}, we further explore how the peak luminosity and peak time {of the magnetar-powered SLSN II emission} depend on the initial spin period ranging from $1$ to $10\,{\rm ms}$, and evaporated material masses of $1$ and $2\,M_\odot$. For a fixed magnetic field, a smaller mass of evaporated material and a lower $P_{\rm i}$ allow the material to achieve higher velocities, with lightcurves evolving more rapidly and producing a brighter peak. However, since {typical MS companions in AIC events have masses} $\sim1-2\,M_\odot$ \citep{Tauris2013,Ruiter2019}, the impact of the evaporated material mass, as shown in Figure \ref{fig:Peak}, is likely limited, whereas the primary influence arises from the magnetar parameters. Figure \ref{fig:Peak} suggests that the peak luminosities of broad-lined SLSNe II from AIC events span from $10^{43}\,{\rm erg}\,{\rm s}^{-1}$ for magnetars with $P_{\rm i}\sim10\,{\rm ms}$ to $10^{45}\,{\rm erg}\,{\rm s}^{-1}$ for those with $P_{\rm i}\sim1\,{\rm ms}$, with peak times typically ranging from several days to several tens of days. These anticipated properties are consistent with those of observed broad-lined SLSNe II. 

{For comparison, we include the bolometric  lightcurves in Figure \ref{fig:Dynamcis} and the observed photometric data in Figure \ref{fig:Peak} for three broad-lined SLSNe II for which magnetar powering has been proposed (SN\,2008es, SN\,2013hx, and PS15br). In Figure \ref{fig:Dynamcis}, we adopt the peak bolometric luminosities reported by \cite{Inserra2018} and use the diffusion timescales inferred from their lightcurve fits as reasonable approximations to the peak times. The bolometric lightcurves and inferred peak parameters of} SN\,2008es and SN\,2013hx can be reproduced by magnetars with initial spin periods of $P_{\rm i}\sim2\,{\rm ms}$ and magnetic field strengths of $B_{\rm p} \sim 3-4\times10^{13}\,{\rm G}$, whereas PS15br requires a slower magnetar with $P_{\rm i} \sim 4-6\,{\rm ms}$ and a stronger magnetic field of $B_{\rm p} \sim 5\times10^{14}\,{\rm G}$. These magnetar parameters are basically consistent with those inferred by \cite{Inserra2018}.

While the optical luminosity of AIC transients can reach up to $10^{43}\,{\rm erg\,s^{-1}}$, their intrinsically short duration of $\sim2-3\,{\rm days}$, often shorter than or comparable to the cadence time of most current optical surveys, presents a significant challenge for detection and typically results in limited data records. Compared to rapidly evolving AIC transients, subsequent bright SLSNe II are easier to detect. If the early-time AIC transients can be recorded by optical survey projects, they may appear as precursor bumps preceding the main SLSN II lightcurve.

\section{Discussion} \label{sec:Conclusions}

In this {\em Letter}, we propose a novel ``magnetar--star binary engine'' model: rapidly rotating magnetars formed after AIC events with MS companions may completely evaporate their companions and transfer rotational energy into heating and accelerating the evaporated stellar material, finally producing broad-lined SLSNe II without narrow H$\alpha$ emission lines. The emission from AIC ejecta may appear as early-time
bumps preceding the main SLSNe II emission but are challenging to detect by current surveys.
To simplify the models, we note that we assume the evaporated material is formed instantaneously following the AIC event and undergoes lateral expansion, rapidly evolving into a quasi-spherical phase. However, since evaporation is a dynamic process, the transition of the evaporated material into a quasi-spherical phase would be delayed. This delay may have little impact on the main SLSN II lightcurves, but the AIC transients may be more significantly affected by the magnetar, potentially increasing the peak bolometric luminosity and decreasing the peak time. However, the impact on the optical peak luminosity and peak time may be less significant. Furthermore, \cite{Zhu2024} suggested this magnetar--star binary engine can operate following an SLSN Ic from the core collapse of a Wolf-Rayet star in a close binary with an MS star companion. Compared to the AIC ejecta, the SN ejecta can have much higher density in the inner low-velocity layers. The evaporated material would rapidly collide with the dense inner layers of the SN ejecta, thereby suppressing lateral expansion. Due to the complexity of the evaporation process and the dynamical evolution of the evaporated material, more detailed and comprehensive numerical simulations are left for future work.

\subsection{Event Rate Density}

\cite{Quimby2013} calculated the rate density of SLSN II based on 3 events, including 2 SLSNe IIn and 1 broad-lined SLSN II, discovered with the ROTSE-IIIb telescope, yielding a local rate density of $151^{+151}_{-82}\,{\rm Gpc}^{-3}\,{\rm yr}^{-1}$. \citet{Galyam2019} inferred that broad-lined SLSNe II constitute on the order of $10\%$ of the total SLSNe II population. \cite{Kangas2022} reported that broad-lined SLSNe II may account for $\sim20\%$ of all SLSNe II in phase I of the Zwicky Transient Facility. Thus, we roughly estimate the rate density of broad-lined SLSNe II to be $\sim14-60\,{\rm Gpc}^{-3}\,{\rm yr}^{-1}$. 

The event rate density of AIC events with MS companions is still highly uncertain. \cite{Wang2018} provided an upper limit estimate for the {Galactic} rate of AIC with MS companions of $\sim1\times10^{-4}\,{\rm yr}^{-1}$, indicating a local rate density of $<10^3\,{\rm Gpc}^{-3}\,{\rm yr}^{-1}$ {assuming a local number density of $\sim0.01\,{\rm Mpc}^{-3}$ for Milky Way-equivalent galaxies \citep{Kopparapu2008}}. Recent population synthesis simulations for AIC events with MS companions by \cite{Ruiter2019} suggested a Galactic rate of $\sim10^{-5}\,{\rm yr}^{-1}$, thereby implying a local rate density of $\sim10^2\,{\rm Gpc}^{-3}\,{\rm yr}^{-1}$. {At this estimated rate density, the AIC channel could match the observed local rate density of broad-lined SLSNe II if $\sim14\%-60\%$ of AIC events with MS companions produce such transients.}

\subsection{Multimessenger Detections}

AICs of WDs are multimessenger sources of gravitational waves (GW), neutrinos, and electromagnetic (EM) radiation. GWs from AIC events can be detected by ground-based telescopes, with an expected horizon distance of $\sim1\,{\rm Mpc}$ for aLIGO {at design sensitivity} and $\sim10\,{\rm Mpc}$ for third-generation GW observatories \citep[e.g.,][]{Longo2023,Kuroda2025}. {Thus, the Galactic event rate estimate given above, $\sim10^{-5}\,{\rm yr}^{-1}$, sets an upper bound on the} {rate of aLIGO detections of AICs with MS companions} within the Milky Way, while the inferred local rate density gives an optimistic detection rate of $\sim10^{-4}\,{\rm yr}^{-1}$ for third-generation GW observatories.
\cite{Kuroda2025} suggested the horizon distance of AIC events detected via IceCube neutrino observations is likely $\lesssim1\,{\rm Mpc}$, indicating a detection rate of $\sim10^{-5}\,{\rm yr}^{-1}$. {These low detection rates make GW and neutrino detections of these events challenging.} In the EM spectrum, besides broad-lined SLSNe II proposed in this {\em Letter}, AIC events have long been suggested as sources of gamma-ray bursts \citep[GRBs;][]{Yi1998,Metzger2008,Cheong2025} and fast radio bursts \citep{Margalit2019}, both of which can be detected cosmologically. So far, no GRBs have been observed in association with broad-lined SLSNe II. It is therefore essential to search for X-ray and radio emission from broad-lined SLSNe II {that is consistent with the expected signatures of off-axis GRB jet afterglows, thereby testing the possible association between these events and GRBs.}

\subsection{Identification}

Besides the characteristic double-peaked lightcurves, we propose several other observational signatures that may help identify this AIC-based channel for broad-lined SLSNe II.

(1) {\em Spectral evolution.} The spectral classification may evolve from SN Ia-like features during the early {AIC} bump to SN II-like features around the main peak, accompanied by a significant evolution in spectral line velocities. The spectra of broad-lined SLSNe II near the main peak are expected to be dominated by H and possibly He absorption lines originating from the evaporated companion material. However, some heavier elements, such as C, O, and iron-group elements, may still {persist} due to the interaction and possible mixing between the AIC ejecta and the evaporated material.

{\em (2) Polarization.} Since the evaporated material is initially concentrated near the equatorial plane and subsequently undergoes lateral expansion, its angular distribution may remain aspherical around the main peak. This asymmetric ejecta geometry could result in detectable polarization signatures along different lines of sight.

{\em (3) Host galaxies.} Unlike core-collapse SNe from massive stars, which closely trace recent star formation with delay times {below} $\sim200\,{\rm Myr}$ \citep[e.g.,][]{Zapartas2017}, AIC events may originate from systems with longer delay times \cite[e.g.,][]{Ruiter2019}. Similarly to SNe Ia, one may expect that AIC events can occur in both star-forming galaxies and {quiescent}  galaxies dominated by old stellar populations \citep[e.g.,][]{Sullivan2006}. Although broad-lined SLSNe II in existing samples have {primarily}  been found in star-forming hosts \citep[e.g.,][]{Inserra2018,Kangas2022}, the future discovery of such an event in a {quiescent} galaxy would favour a progenitor channel with a long delay time and a plausible AIC-based origin.

\subsection{Transients from AIC Events with Helium Stars and Red Giant Stars}

In addition to MS companions, possible donors in AIC events also include helium stars and red giant stars, both of which can be evaporated by the post-AIC newborn magnetars, potentially powering bright transients through our proposed magnetar--star binary engine. For helium-star donors, the {observable signatures are} expected to be magnetar-powered helium-rich SLSNe I (i.e., SLSNe Ib). To date, several SLSNe Ib have been reported \citep[e.g.,][]{Yan2020,Zhu2023}, which may represent a small fraction of the overall SLSN I population. {Some of these could} originate from AIC events with helium-star companions.

For red giant star donors, detailed binary evolution simulations by \cite{Tauris2013} revealed that the donor star masses can be $\sim1\,M_\odot$, with orbital periods ranging from $\sim50$ to $500\,{\rm days}$ and corresponding orbital separations between $\sim0.4$ and $2\,{\rm AU}$. Following Equation (\ref{equ:EvaporationTimescale}), the full evaporation of red giant stars by newborn magnetars is expected to be extremely rapid due to their significantly expanded envelopes and large radii, {faster than the orbital timescsale}. Thus, the evaporated material is expected to be directed from the magnetar toward the red giant star. In addition, Equation (\ref{equ:OpenningAngleEvolution_EV}) indicates that the large initial radius of the evaporated material, equal to the orbital separation, can significantly suppress lateral expansion. This results in a highly anisotropic distribution of the evaporated material and correspondingly anisotropic radiation.

\begin{acknowledgments}

We thank Jim Fuller, He Gao, {Ryosuke Hirai}, Yacheng Kang, Daniel Kasen, Zhuo Li, Liang-Duan Liu, Anthony Piro, Bo Wang, Yuan-Pei Yang, Yun-Wei Yu, and Bing Zhang for very helpful discussions.  {We acknowledge support from the Australian Research Council (ARC) Centre of Excellence for Gravitational Wave Discovery (OzGrav), through project number CE230100016.} JPZ is partially supported by the Research Talent Hub for ITF project (RTH-ITF; Project No. PiH/270/25GS) from the Innovation Technology Commission of Hong Kong SAR.

\end{acknowledgments}

\software{\texttt{Python}, \url{https://www.python.org}; \texttt{Procreate}, \url{https://procreate.com}}

\bibliography{ms}{}
\bibliographystyle{aasjournalv7}

\end{document}